\documentclass[%
reprint,
superscriptaddress,
 amsmath,amssymb,
 aps,
 pra,
]{revtex4-1}

\usepackage{float}
\usepackage{graphicx}
\usepackage{dcolumn}
\usepackage{bm}

\usepackage[utf8]{inputenc} 

\usepackage{multirow}
\usepackage[warn]{mathtext}
\usepackage{amsfonts}
\usepackage{amsmath}
\usepackage{amssymb}
\usepackage{braket}
\usepackage{bbold}
\usepackage{textcomp} 
\usepackage{indentfirst} 
\usepackage{amsmath} 
\usepackage{graphicx}

\DeclareGraphicsExtensions{.pdf,.png,.jpg}

\usepackage{hyperref}

\usepackage{algpseudocode}

\usepackage[nottoc]{tocbibind}

\usepackage{xcolor}
\hypersetup{
    colorlinks,
    linkcolor={red!50!black},
    citecolor={blue!50!black},
    urlcolor={blue!80!black}
}



\begin{document}

    \title{Microwave-Driven Quantum State Transfer between Fluxoniums}

    \author{P.A.~Gladilovich}
    \email{pa.gladilovich@misis.ru}
    \affiliation{National University of Science and Technology MISIS, Moscow 119049, Russia}
 
    \author{R.A.~Migdisov}
    \affiliation{National University of Science and Technology MISIS, Moscow 119049, Russia}

    \author{A.V.~Sabluk}
    \affiliation{National University of Science and Technology MISIS, Moscow 119049, Russia}

    \author{N.A.~Maleeva}
    \affiliation{National University of Science and Technology MISIS, Moscow 119049, Russia}

\date{\today}
 
	\begin{abstract}
    We numerically investigate a microwave-driven quantum state transfer between two fluxoniums coupled through a common half-wave bus resonator. Local microwave flux drives activate resonator-mediated transfer while both qubits remain at fixed dc sweet-spot bias, without direct driving of the bus or modulation of the qubit-bus couplings. Unitary multilevel simulations yield an excitation-transfer fidelity of 99.977\% on a 50~ns timescale using rectangular drive pulses. Process reconstruction for arbitrary-state transfer using the same control
    sequence gives a phase-corrected fidelity of 99.810\%,
    with the remaining process error dominated by imperfect
    ground-branch preservation. The optimal control parameters for excitation transfer and
    ground-branch preservation differ, indicating that excitation-transfer
    optimization alone is insufficient for high-fidelity arbitrary-state
    transfer.
    \end{abstract}
	
\maketitle

\section{Introduction} 
Superconducting quantum circuits are among the most mature platforms for quantum information processing. Advances in device fabrication, coherence, calibration, and control have enabled programmable processors with high-fidelity single- and two-qubit operations \cite{Barends2014,Sung2021,Li2024,Rower2024}, increasingly complex algorithms\cite{Arute2019,Kandala2019,QuantumEchoes2025,ZhangEchoes2025}, and repeated demonstrations of quantum error correction \cite{Acharya2023,Acharya2025}. Continued scaling, however, requires more than improving the performance of individual qubits. A useful processor must also distribute quantum information across a growing device while limiting frequency crowding, parasitic interactions, control-line density, and correlated errors \cite{Sete2021,Cheng2023,Yang2024}. These requirements make connectivity and the hardware used to mediate it a central constraint on the architecture of superconducting quantum processors.

Even as scalability shifts the focus beyond individual-qubit performance, the properties of the qubit itself remain consequential, and fluxonium offers a particularly promising alternative to the widely used transmon \cite{Mazhorin2024}.
Its inductively shunted Josephson circuit combines suppressed sensitivity to charge noise with a strongly anharmonic spectrum and long coherence times at the half-flux-quantum sweet spot \cite{Manucharyan2009,Nguyen2019}.
These properties have enabled single-qubit fidelities above \(99.99\%\) \cite{Rower2024} and two-qubit fidelities approaching \(99.9\%\) in several coupling architectures \cite{Bao2022,Moskalenko2022,Ding2023,Zhang2024}.
The large anharmonicity also yields well-resolved non-computational transitions that can be selectively addressed by microwave drives \cite{Bao2022,Nie2024}.
Fluxonium therefore offers attractive ingredients for low-error quantum computation, but realizing these device-level advantages in a processor requires a coupling scheme that provides strong, selective interactions for gate operations while suppressing parasitic effects as the scheme is extended beyond a single qubit pair.

At the two-qubit level, high-fidelity fluxonium gates have been demonstrated using direct capacitive or inductive interactions and nonlinear tunable couplers \cite{Bao2022,Moskalenko2022,Ding2023,Zhang2024,Lin2025}. Recently, the tunable-coupler approach has been extended to a 22-qubit linear processor \cite{Zhan2026}, while a smaller resonator-coupled processor has realized the first connectivity-four fluxonium unit cell \cite{Schirk2026}.
These results represent important steps toward two-dimensional layouts, but they also expose hardware costs that grow with connectivity: the limited capacitance budget of fluxoniums, increasing circuit complexity, and more demanding routing of local couplers. 

Linear resonators, which serve as couplers in the connectivity-four processor \cite{Schirk2026}, offer favorable hardware properties for mediating fluxonium interactions: junction-free fabrication, flexible routing across the device, and reduced capacitive loading through high-impedance design \cite{Schirk2026,Rosenfeld2024,Xiong2026}.
The fluxonium–resonator–fluxonium architecture has so far been employed primarily for controlled-phase gates, with a microwave drive applied to the resonator generating a qubit-state-dependent phase \cite{Schirk2026,Rosenfeld2024,Xiong2026}.
The same shared harmonic mode also supports a complementary class of operations based on coherent exchange across spatially separated qubits, providing a bosonic channel for quantum-information transport \cite{Majer2007,Sillanpaa2007,Kurpiers2018,Axline2018,Zhong2019,Chang2020,Burkhart2021,Zhong2021,Yan2022,Niu2023,Qiu2025,Croot2025,Renger2026}.

Quantum state transfer (QST) is a natural application of resonator-mediated coherent exchange \cite{Sillanpaa2007,Zhong2019,Chang2020,Burkhart2021,Zhong2021,Niu2023,Qiu2025}.
A QST operation transfers an arbitrary quantum state from a sender to a
receiver initialized in ground state, ideally implementing an
identity channel from the sender input to the receiver output
\cite{Bechtold2025}, while returning the sender to ground state and
the mediating mode to vacuum.
Superconducting QST has been demonstrated through microwave channels ranging from on-chip resonators \cite{Majer2007, Zhong2019} to cable interconnects \cite{Burkhart2021,Zhong2021,Niu2023,Qiu2025}, in both standing-mode \cite{Zhong2021,Niu2023} and itinerant-photon \cite{Kurpiers2018,Axline2018} regimes. 
For standing-mode transfer, bright-state protocols achieve fast exchange through transient population of the communication mode, whereas dark-state protocols suppress mode occupation through slower adiabatic evolution \cite{Croot2025}. Experimental implementations of standing-mode QST have commonly relied on tuning the qubits from their high-coherence idle bias into resonance with a selected communication mode \cite{Zhong2019,Zhong2021,Yan2022,Niu2023}.
Fixed-frequency implementations have also been demonstrated using itinerant-photon protocols, which transfer states through shaped emission and absorption of propagating microwave wave packets \cite{Kurpiers2018,Zhong2019,Qiu2025}.
Beyond state transfer itself, QST has enabled remote entanglement generation and the integration of separate modules into larger quantum processors \cite{Burkhart2021,Zhong2021,Niu2023,Qiu2025}.
For fluxonium, first steps towards a QST operation have already been demonstrated through coherent mapping of a qubit excitation onto resonator and traveling-photon modes \cite{Wang2024,Nie2024}, but these
experiments do not demonstrate end-to-end transfer of an arbitrary
state.

In this work, we numerically investigate microwave-driven quantum state
transfer between two fluxoniums coupled through a common half-wave
bus resonator. 
The proposed operation combines two microwave-activated
exchanges between dressed states of the fluxonium--resonator subsystems
involving higher fluxonium levels, analogous to the Raman-assisted process
demonstrated in a transmon--resonator system \cite{Zeytinoglu2015}, to
realize an end-to-end state transfer protocol.
Here, both fluxoniums remain at fixed dc sweet-spot bias, while local
microwave flux drives activate resonator-mediated transfer without
direct driving of the bus or modulation of the qubit--bus couplings.
Unitary multilevel simulations demonstrate high-fidelity excitation
transfer on a \(50~\mathrm{ns}\) timescale using
rectangular drive pulses (abrupt turn-on and turn-off).
For arbitrary-state
transfer with the same control sequence, we obtain a phase-corrected process fidelity of
\(99.810\%\). 
The remaining process error is dominated by imperfect preservation of
the logical ground branch, which should remain unchanged during ideal
transfer. The analysis of both logical branches reveals
a mismatch between their optimal control parameters, motivating
joint optimization for further improvement of arbitrary-state QST.

\section{Circuit architecture and dressed spectrum}

\begin{figure}
\centering
\includegraphics[width=0.48\textwidth]{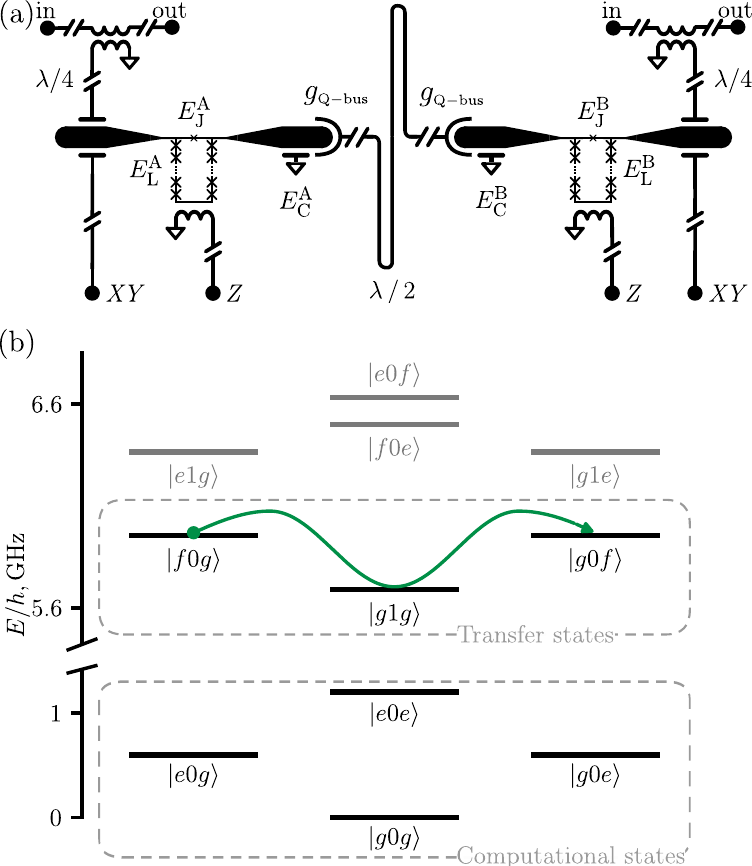}
\caption{\label{fig:circuit_spectrum}(a) Circuit architecture consisting of two fluxoniums,
\(A\) and \(B\), capacitively coupled to a common half-wave bus
resonator. Each fluxonium is equipped with local \(Z\) and \(XY\)
control lines and a readout resonator.
(b) Relevant dressed-state spectrum at the half-flux-quantum sweet
spot. States are ordered as fluxonium \(A\)--bus--fluxonium \(B\) and
labeled according to the dominant bare product state.
The computational and transfer subspaces are indicated together with
the resonator-mediated pathway
\(\lvert f0g\rangle\rightarrow\lvert g1g\rangle
\rightarrow\lvert g0f\rangle\), activated by local microwave flux
drives.}
\end{figure}

We consider two fluxoniums, \(A\) and \(B\), capacitively coupled
to a common half-wave bus resonator, as shown in Fig.~1(a). Each
fluxonium is equipped with an independent flux-control \(Z\) line and a
microwave \(XY\) control line. Both qubits remain dc-biased at the half-flux-quantum sweet spot, while
resonator-mediated state transfer is driven by microwave flux modulation applied to the local \(Z\) control lines. The bus is not driven directly, and the qubit--bus couplings remain fixed throughout the transfer.

The computational encoding uses the ground and first excited qubit levels, denoted \(g\) and \(e\), while the transfer stage uses the
ground and second excited levels, \(g\) and \(f\). The local \(XY\) control can map \(e\) to \(f\) before transfer and reverse this mapping afterward. These encoding and decoding operations are not included in the simulations below. The full circuit also contains individual quarter-wave resonators for multiplexed qubit readout, which do not participate in the transfer dynamics and are therefore omitted from the model.

The static circuit Hamiltonian is written as
\begin{equation}
\hat{\mathcal H}
=
\hat{\mathcal H}_0+\hat{\mathcal H}_{\rm int},
\label{eq:static_hamiltonian}
\end{equation}
with
\begin{multline}
\frac{\hat{\mathcal{H}}_0}{h}
=
\sum_{i=A,B}
\left[
4E_{C}^i\hat{n}_i^2
+ \frac{E_{L}^i}{2}\left(\hat{\phi}_i - \phi_{e}^i\right)^2
- E_{J}^i\cos(\hat{\phi}_i)
\right] \\
+ \frac{\omega_{bus}}{2\pi}\hat{a}^\dagger\hat{a},
\label{eq:uncoupled_hamiltonian}
\end{multline}
and
\begin{equation}
\frac{\hat{\mathcal H}_{\rm int}}{h}
=
g_{\rm Q-bus}
\sum_{i=A,B}
\hat n_i
\left(\hat a^\dagger+\hat a\right).
\label{eq:interaction_hamiltonian}
\end{equation}
Here, \(E_C^i\), \(E_L^i\), and \(E_J^i\) denote the charging,
inductive, and Josephson energies of fluxonium \(i\), respectively, expressed in frequency units, i.e., divided by \(h\).
The dimensionless operators \(\hat\phi_i\) and \(\hat n_i\) represent
the reduced phase and its conjugate charge. The reduced external flux
is denoted by \(\phi_e^i\), and both qubits are operated at
\(\phi_e^A=\phi_e^B=\pi\), corresponding to the
half-flux-quantum sweet spot. The bus mode is characterized by the angular frequency \(\omega_{\rm bus}\) and the bosonic ladder operators \(\hat a\) and \(\hat a^\dagger\). The capacitive coupling between each fluxonium and the bus is described by \(g_{\rm Q-bus}\), which includes the zero-point fluctuation amplitude of the bus mode. The circuit parameters used throughout the simulations are listed in Table~\ref{tab:circuit_parameters}, with \(E_J^A=E_J^B=E_J\),
\(E_L^A=E_L^B=E_L\), \(E_C^A=E_C\) and \(E_C^B=E_C+0.1~\mathrm{MHz}\). The small difference in \(E_C\) between the two fluxoniums is introduced to remove
the degeneracy of the initial and target transfer states.

In order to describe the coupled system, we distinguish bare product states from the eigenstates of the full static Hamiltonian. Bare states
\(\lvert i n k\rangle_b\) are eigenstates of
\(\hat{\mathcal H}_0\) in Eq.~\ref{eq:uncoupled_hamiltonian}, where
\(i\) and \(k\) label the local fluxonium levels and \(n\) denotes the bus photon number. The diagonalization of
\(\hat{\mathcal H}\) in Eq.~\ref{eq:static_hamiltonian} defines the dressed states \(\lvert i n k\rangle\), labeled according to the bare product state with the largest overlap. The corresponding dressed spectrum is shown in
Fig.~\ref{fig:circuit_spectrum}(b).

\begin{table}[t]
\centering
\caption{Circuit parameters used in the numerical simulations.}
\label{tab:circuit_parameters}
\begin{tabular}{ccccc}
\hline\hline
\(E_J\) & \(E_L\) & \(E_C\) & \(\omega_{\rm bus}/2\pi\) & \(g_{\rm Q-bus}\) \\
(GHz) & (GHz) & (GHz) & (GHz) & (MHz) \\
\hline
6.25 & 1.20 & 1.53 & 5.69 & 280 \\
\hline\hline
\end{tabular}
\end{table}

Within the dressed spectrum, the conventional \(g/e\) computational subspace is represented by
\(\lvert g0g\rangle\), \(\lvert e0g\rangle\),
\(\lvert g0e\rangle\) and \(\lvert e0e\rangle\), as indicated in Fig.~\ref{fig:circuit_spectrum}(b). During state transfer, the logical excitation is carried by the
\(f\) level instead of the \(e\) level used for computation. The corresponding transfer subspace is formed by
\(\lvert f0g\rangle\), \(\lvert g1g\rangle\), and
\(\lvert g0f\rangle\), with the dynamics dominated by the pathway
\begin{equation}
\lvert f0g\rangle
\leftrightarrow
\lvert g1g\rangle
\leftrightarrow
\lvert g0f\rangle.
\label{eq:transfer_pathway}
\end{equation}

The three transfer states have distinct bare-state compositions \cite{Gladilovich2026}. The dressed bus state \(\lvert g1g\rangle\) retains a squared overlap of
more than 99\% with the corresponding bare state
\(\lvert g1g\rangle_b\). The dressed endpoint states \(\lvert f0g\rangle\) and
\(\lvert g0f\rangle\) contain approximately \(82.2\%\) of the corresponding bare states \(\lvert f0g\rangle_b\) and
\(\lvert g0f\rangle_b\). Dressing introduces an additional \(17.8\%\) contribution from \(\lvert e1g\rangle_b\) and
\(\lvert g1e\rangle_b\), respectively, providing the local flux operators with direct access to the transfer transitions in Eq.~\ref{eq:transfer_pathway}. Quantitatively,
\(\left|\langle g1g|\hat\phi_A|f0g\rangle\right|=1.034\equiv d_A\) and
\(\left|\langle g0f|\hat\phi_B|g1g\rangle\right|=1.034\equiv d_B\), which remain substantial compared to the computational transitions
\(\left|\langle e0g|\hat\phi_A|g0g\rangle\right|=1.733\) and
\(\left|\langle g0e|\hat\phi_B|g0g\rangle\right|=1.734\).

Finally, we characterize the residual static interaction within the computational subspace through the conditional frequency shift
\(\zeta_{AB}
=f_{\lvert e0e\rangle}
-f_{\lvert e0g\rangle}
-f_{\lvert g0e\rangle}
+f_{\lvert g0g\rangle}\), where \(f_{\psi}=E_{\psi}/h\) denotes the frequency of the corresponding dressed eigenstate. Using the parameters listed in Table~\ref{tab:circuit_parameters}, we
obtain \(\zeta_{AB}=-2.76~\mathrm{kHz}\), indicating a weak residual \(ZZ\) interaction at the operating point.

\begin{figure*}
\centering
\includegraphics[width=0.98\textwidth]{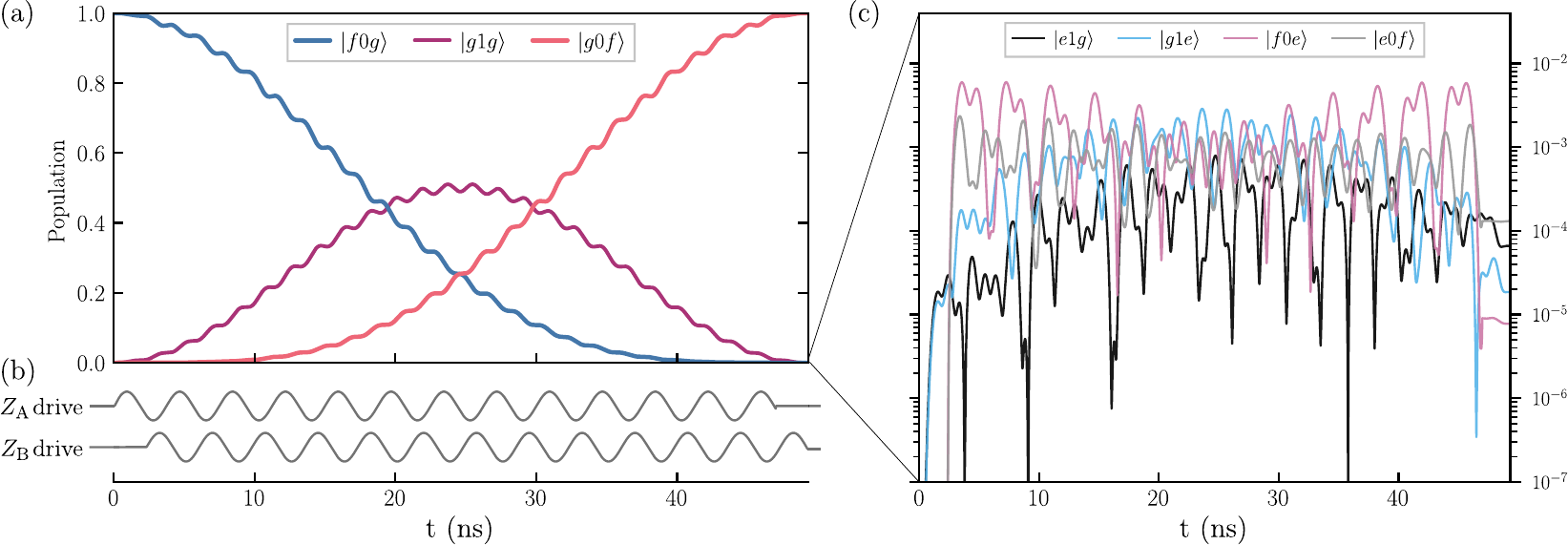}
\caption{\label{fig:transfer_dynamics} Excitation-transfer dynamics from fluxonium \(A\) to fluxonium \(B\)
for the \(t_g=49.33~\mathrm{ns}\) control sequence.
(a) Populations of the dressed states
\(\lvert f0g\rangle\), \(\lvert g1g\rangle\), and
\(\lvert g0f\rangle\), showing transfer through substantial transient occupation of the dressed bus state.
(b) Optimized local microwave flux drives applied to fluxonium \(A\) and fluxonium \(B\).
(c) Transient populations of \(\lvert e1g\rangle\), \(\lvert g1e\rangle\), \(\lvert f0e\rangle\), and \(\lvert e0f\rangle\), shown on a logarithmic scale.}
\end{figure*}

\section{Microwave-driven excitation transfer}

In order to activate the transfer pathway in Eq.~\ref{eq:transfer_pathway} from
fluxonium \(A\) to fluxonium \(B\), we apply local microwave
flux drives to fluxoniums \(A\) and \(B\), addressing the
\(\lvert f0g\rangle\leftrightarrow\lvert g1g\rangle\) and
\(\lvert g1g\rangle\leftrightarrow\lvert g0f\rangle\)
transitions, respectively. The corresponding drive term added to the static Hamiltonian is
\begin{equation}
\frac{\hat{\mathcal H}_{\rm drive}(t)}{h}
=
\sum_{i=A,B}
\epsilon_i w_i(t)
\sin\!\left[2\pi f_i(t-t_i)\right]\hat\phi_i ,
\label{eq:drive_hamiltonian}
\end{equation}
where \(f_i\), \(t_i\) and \(\epsilon_i\) denote the carrier frequency, pulse start time and drive
amplitude applied to fluxonium \(i\), respectively. The functions
\(w_i(t)\) define rectangular pulse windows with abrupt turn-on and
turn-off. Both pulses have the same duration, with the fluxonium \(A\) drive applied first and the fluxonium \(B\) drive delayed by \(\Delta t=t_B-t_A\). The total time-dependent Hamiltonian is
\(\hat{\mathcal H}(t)=\hat{\mathcal H}
+\hat{\mathcal H}_{\rm drive}(t)\).

The corresponding coherent evolution in the laboratory frame is described by the time-ordered propagator
\begin{equation}
\hat U(t,0)
=
\mathcal{T}
\exp\left[
-\frac{i}{\hbar}
\int_0^t
\hat{\mathcal H}(t')\,dt'
\right],
\label{eq:time_evolution}
\end{equation}
which is evaluated numerically through matrix exponentiation on a
discrete time grid. For an initial dressed state \(\lvert f0g\rangle\), we quantify the
excitation transfer by the target-state population
\begin{equation}
F_{\rm exc}(t_g)
=
\left|
\langle g0f|
\hat U(t_g,0)
|f0g\rangle
\right|^2,
\label{eq:excitation_fidelity}
\end{equation}
where \(t_g\) denotes the total transfer duration along the pathway in Eq.~\eqref{eq:transfer_pathway}. Population outside
the target dressed state at \(t_g\) is denoted by
\(P_{\rm unw}=1-F_{\rm exc}\), including residual population of the
initial state and the bus mode. The \(17.8\%\) \(\lvert g1e\rangle_b\) component of the dressed target
\(\lvert g0f\rangle\), discussed in Sec.~2, is not counted as residual
bus population. For each fixed common pulse duration \(\tau\) and relative delay
\(\Delta t\), we optimize four control parameters: the two carrier
frequencies \(f_A\) and \(f_B\) and the two drive amplitudes
\(\epsilon_A\) and \(\epsilon_B\). The four-dimensional search is
performed using a bounded nonlinear least-squares method with
\(P_{\rm unw}\) as the residual. The relative delay is varied separately,
and the value yielding the minimum \(P_{\rm unw}\) is selected. Each subsystem is represented by six levels. The full static Hamiltonian
in Eq.~\eqref{eq:static_hamiltonian} is diagonalized, and the lowest
60 dressed states are retained for the coherent-evolution calculation.
Convergence of the calculation is verified by refining the time grid by
a factor of two, which changes \(P_{\rm unw}\) by less than \(10^{-7}\).

\begin{figure*}
\centering
\includegraphics[width=0.96\textwidth]{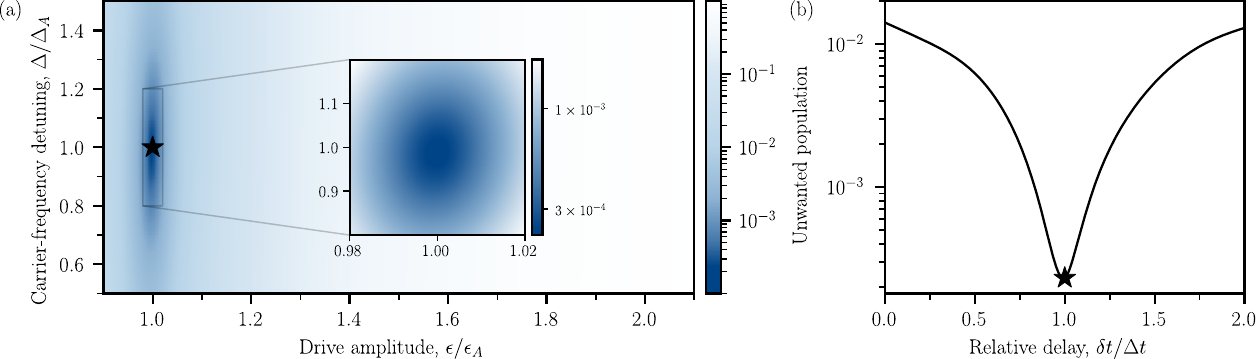}
\caption{\label{fig:transfer_landscape} Endpoint unwanted population \(P_{\rm unw}\) dependence on
control-sequence parameters for excitation transfer.
(a)~\(P_{\rm unw}\)~versus fluxonium \(A\) drive amplitude
and carrier-frequency detuning, normalized to the optimized
values \(\epsilon_A\) and \(\Delta_A\), respectively.
The inset resolves the vicinity of the local minimum within
\(\pm2\%\) of \(\epsilon_A\) and \(\pm20\%\) of \(\Delta_A\).
The other control-sequence parameters
\(\epsilon_B\), \(\Delta_B\), and \(\Delta t\)
are fixed at optimized values.
The corresponding dependence on the fluxonium \(B\) control
parameters exhibits a similar compact local minimum and
is not shown.
(b) \(P_{\rm unw}\) versus the relative delay between
the fluxonium \(A\) and \(B\) control pulses, normalized to
the optimized value \(\Delta t\). The other control-sequence parameters
\(\epsilon_A\), \(\Delta_A\), \(\epsilon_B\) and \(\Delta_B\)
are fixed at optimized values. The stars indicate the optimized
\(t_g=49.33~\mathrm{ns}\) control sequence of
Fig.~\ref{fig:transfer_dynamics}.}
\end{figure*}

The state-population dynamics and optimized control sequence
for a \(t_g=49.33~\mathrm{ns}\) transfer are shown in
Fig.~\ref{fig:transfer_dynamics}. The two \(\tau= 47~\mathrm{ns}\) pulses in Fig.~\ref{fig:transfer_dynamics}(b)
use carrier frequencies \(f_A=266.60~\mathrm{MHz}\) and
\(f_B=266.76~\mathrm{MHz}\), with corresponding drive amplitudes
\(\epsilon_A=13.93~\mathrm{MHz}\) and
\(\epsilon_B=13.89~\mathrm{MHz}\). 
The carrier-frequency detunings, defined as the static dressed-state
transition frequency minus the applied carrier frequency, are
\(\Delta_A=-1.47~\mathrm{MHz}\) and
\(\Delta_B=-1.44~\mathrm{MHz}\).
The relative delay between pulses is
\(\Delta t=2.33~\mathrm{ns}\). 
The resulting excitation-transfer
fidelity reaches \(F_{\rm exc}=99.977\%\). As shown in Fig.~\ref{fig:transfer_dynamics}(a), population evolves
from \(\lvert f0g\rangle\) to \(\lvert g0f\rangle\) through substantial
transient occupation of \(\lvert g1g\rangle\), reaching approximately
\(0.5\) near the middle of the transfer and indicating a
bright-state-like mechanism. Figure~\ref{fig:transfer_dynamics}(c) tracks transient populations in
\(\lvert e1g\rangle\), \(\lvert g1e\rangle\),
\(\lvert f0e\rangle\), and \(\lvert e0f\rangle\), with the total
endpoint unwanted population suppressed to
\(P_{\rm unw}=2.32\times10^{-4}\).
The three-state transfer subspace therefore captures the dominant
pathway, while the endpoint error remains determined by the full
multilevel dynamics.

To quantify the accuracy of the isolated three-state description, we apply the optimized control sequence shown in Fig.~\ref{fig:transfer_dynamics}(b) while restricting the dynamics to the subspace \(\{\lvert f0g\rangle,\lvert g1g\rangle,\lvert g0f\rangle\}\). Taking the energy of \(\lvert g1g\rangle\) as the reference,
we transform to a rotating frame defined by the carrier
frequencies \(f_A\) and \(f_B\) for the dressed states
\(\lvert f0g\rangle\) and \(\lvert g0f\rangle\), respectively.
Absorbing the constant drive phases into the basis states, the rotating-wave approximation then gives
\begin{equation}
\frac{\hat H_{\rm RWA}}{h}=
\begin{pmatrix}
\Delta_A & J_A & 0\\
J_A & 0 & J_B\\
0 & J_B & \Delta_B
\end{pmatrix},
\qquad
J_i=\frac{\epsilon_i d_i}{2}.
\label{eq:RWA}
\end{equation}
For the delayed rectangular-pulse sequence, the corresponding piecewise propagator is
\begin{equation}
\hat U_{\rm RWA}=
e^{-i\hat H_B\Delta t/\hbar}
e^{-i\hat H_{\rm RWA}(\tau-\Delta t)/\hbar}
e^{-i\hat H_A\Delta t/\hbar},
\label{eq:RWA_propagator}
\end{equation}
where
\(\hat H_A\) and \(\hat H_B\) are obtained from
\(\hat H_{\rm RWA}\) by setting \(J_B=0\) and \(J_A=0\),
respectively. At \(t_g=49.33~\mathrm{ns}\), the reduced model gives
\(F_{\rm exc}^{\rm RWA}
=|\langle g0f|\hat U_{\rm RWA}|f0g\rangle|^2
\simeq98.726\%\), differing from the multilevel result by
\(\Delta F_{\rm exc}=F_{\rm exc}-F_{\rm exc}^{\rm RWA}
\simeq1.25\times10^{-2}\). A similar limitation of a reduced model was demonstrated for the Raman-assisted process in the transmon--resonator system~\cite{Zeytinoglu2015}, where a rectangular drive pulse with abrupt turn-on and turn-off produces substantial transient population outside the two-state subspace, exceeding \(10^{-1}\) during the \(50~\mathrm{ns}\) process. In the present fluxonium system, although the abrupt rectangular control sequence of Fig.~\ref{fig:transfer_dynamics}(b) keeps the transient population outside the three-state transfer subspace below \(10^{-2}\) throughout the transfer (Fig.~\ref{fig:transfer_dynamics}(c)), the reduced description still differs appreciably from the multilevel result at the endpoint.

Within the multilevel model, the optimized control parameters
of the \(t_g=49.33~\mathrm{ns}\) transfer  of Fig.~\ref{fig:transfer_dynamics} correspond to a well-defined
local minimum of the endpoint unwanted population \(P_{\rm unw}\), as illustrated in
Fig.~\ref{fig:transfer_landscape}. With the remaining control
parameters fixed, variations of
\(\epsilon_A\) and \(\Delta_A\) by approximately \(\pm10\%\)
increase \(P_{\rm unw}\) to \((2.24\text{--}2.30)\times10^{-2}\)
and \((3.40\text{--}4.06)\times10^{-4}\), respectively.
For a \(\pm1\%\) variation of the relative delay
(\(\simeq23~\mathrm{ps}\)), \(P_{\rm unw}\) remains below
\(2.40\times10^{-4}\), whereas eliminating the relative
delay increases \(P_{\rm unw}\) above \(10^{-2}\).

\begin{table}[t]
\centering
\caption{Excitation-transfer fidelity for two representative
sets of relaxation times.}
\label{tab:relaxation}
\begin{tabular}{lcc}
\hline\hline
 Parameter & Set I & Set II \\
\hline
\(T_{1,eg}\) (\(\mu\mathrm{s}\)) & 10 & 100 \\
\(T_{1,fe}\) (\(\mu\mathrm{s}\)) & 3 & 69 \\
\(1/\kappa_{\rm bus}\) (\(\mu\mathrm{s}\)) & 3 & 69 \\
\hline
\(\mathcal F_{\rm exc}(25.02~\mathrm{ns})\) & 99.016\% & 99.831\% \\
\(\mathcal F_{\rm exc}(49.33~\mathrm{ns})\) & 98.300\% & 99.900\% \\
\hline\hline
\end{tabular}
\end{table}

\begin{figure}
\centering
\includegraphics[width=0.48\textwidth]{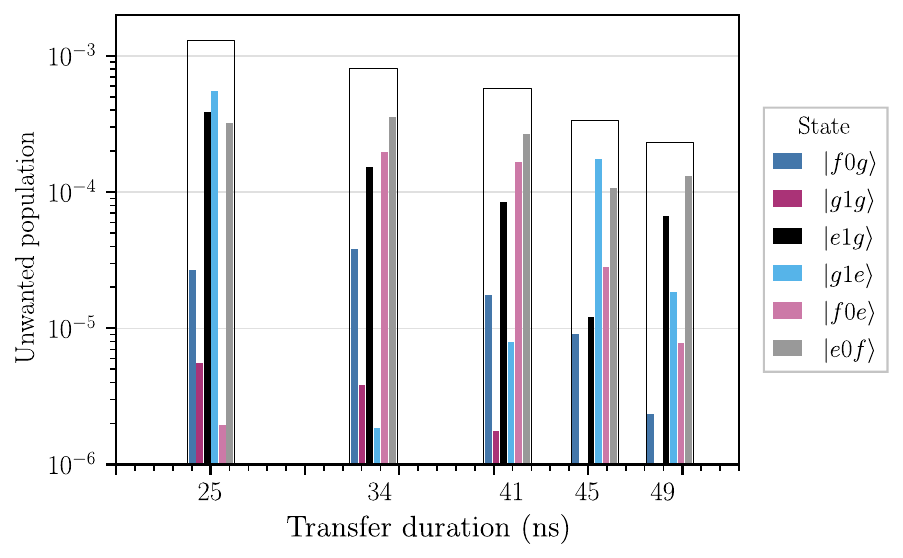}
\caption{\label{fig:transfer_unwanted} Endpoint unwanted populations for optimized excitation transfer from
fluxonium \(A\) to fluxonium \(B\) at different transfer durations.
Colored bars show the populations of selected unwanted dressed states,
while open bars indicate the total unwanted population
\(P_{\rm unw}\). The vertical axis is logarithmic. For
the \(49.33~\mathrm{ns}\) sequence,
\(P_{g1g}=6.35\times10^{-8}\) lies below the displayed range.}
\end{figure}

The duration dependence of the endpoint unwanted population is summarized in
Fig.~\ref{fig:transfer_unwanted}. For optimized transfers spanning \(t_g=25.02\) -- \(49.33~\mathrm{ns}\),
\(P_{\rm unw}\) decreases from \(1.30\times10^{-3}\) to
\(2.32\times10^{-4}\), while the individual unwanted-state populations
vary nonmonotonically. The reduction of \(P_{\rm unw}\) with increasing transfer duration
naturally raises the question of how this trend is modified by energy
relaxation.

In order to account for energy relaxation, we replace the unitary evolution by a Lindblad master equation
\begin{equation}
\dot{\rho}
=
-\frac{i}{\hbar}
\left[
\hat{\mathcal H}(t),\rho
\right]
+
\sum_k
\left(
\hat L_k\rho\hat L_k^\dagger
-
\frac{1}{2}
\left\{
\hat L_k^\dagger\hat L_k,\rho
\right\}
\right),
\label{eq:lindblad}
\end{equation}
including independent relaxation channels 
\(\hat L_{eg}^{(i)}
=
1/\sqrt{T_{1,eg}}\,|g\rangle_i\langle e|\) and \(\hat L_{fe}^{(i)}
=
1/\sqrt{T_{1,fe}}\,|e\rangle_i\langle f|\)
for each fluxonium, together with photon loss from the bus mode 
\(\hat L_{\rm bus}=\sqrt{\kappa_{\rm bus}}\hat a\).
The corresponding collapse operators are constructed on the
uncoupled product basis and transformed to the dressed basis used for the time-dependent evolution. This phenomenological model includes downward energy relaxation only, while thermal excitation, pure dephasing, and drive noise are neglected.

For the dissipative evolution, we define excitation-transfer fidelity as
\begin{equation}
\mathcal F_{\rm exc}(t_g)
=
\langle g0f|\rho(t_g)|g0f\rangle,
\label{eq:dissipative_fidelity}
\end{equation}
with \(\rho(0)=\lvert f0g\rangle\langle f0g\rvert\). The resulting fidelities are summarized in Table~\ref{tab:relaxation}. Among the two durations considered, the
shorter transfer is preferable for shorter relaxation times, whereas
the longer transfer benefits from smaller endpoint unwanted
population for longer relaxation times. Also, for the circuit parameters listed in Table~\ref{tab:circuit_parameters}, the small transient population of higher fluxonium states reduces the contribution of additional relaxation channels. During the \(t_g=49.33~\mathrm{ns}\) transfer, the populations of \(\lvert h0g\rangle\) and \(\lvert g0h\rangle\) remain below \(10^{-5}\), 
i.e. at least three orders of magnitude
lower than the estimated drive-induced population of the
\(\lvert h0\rangle\) state during the related \(50~\mathrm{ns}\)
Raman-assisted process in the transmon--resonator
system~\cite{Zeytinoglu2015} (associated with the small anharmonicity of the transmon, even when finite rise times are introduced to the pulse envelope).

\begin{figure}
\centering
\includegraphics[width=0.48\textwidth]{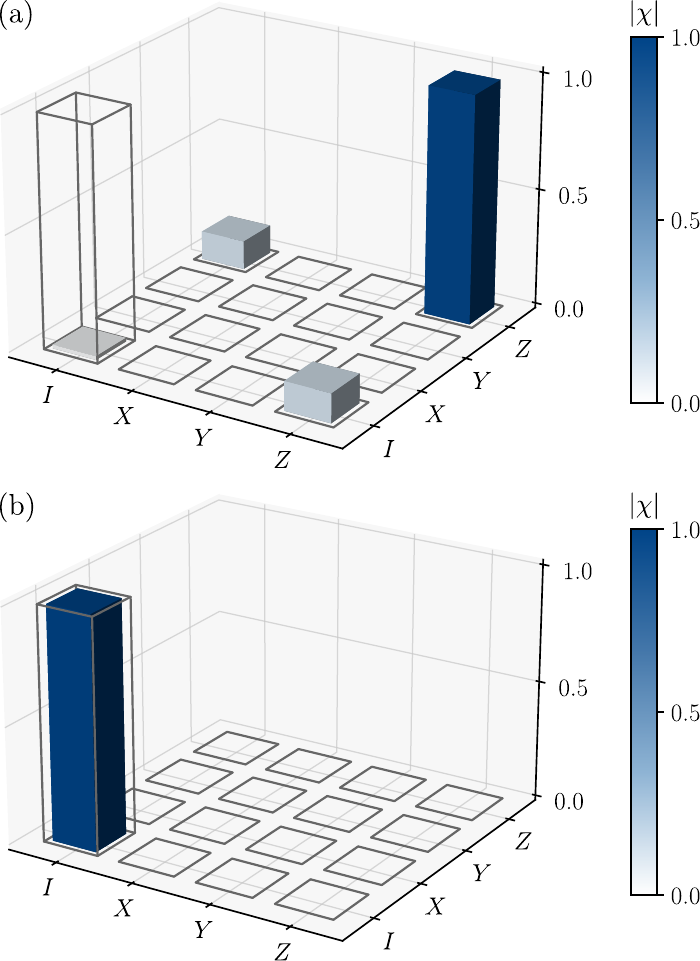}
\caption{\label{fig:process_matrix} Magnitude of the process matrix \(\lvert\chi\rvert\) reconstructed
under unitary evolution in the Pauli basis \(\{I,X,Y,Z\}\) for the
\(t_g=49.33~\mathrm{ns}\) control sequence.
(a) Process matrix before correction of the accumulated relative phase,
with \(F_{\rm process}=1.564\%\).
(b) Process matrix after applying the output phase correction, yielding
\(F_{\rm process}=99.810\%\).
The wireframe indicates the ideal identity process, and both panels use
the same scale.}
\end{figure}

\begin{figure*}
\centering
\includegraphics[width=0.96\textwidth]{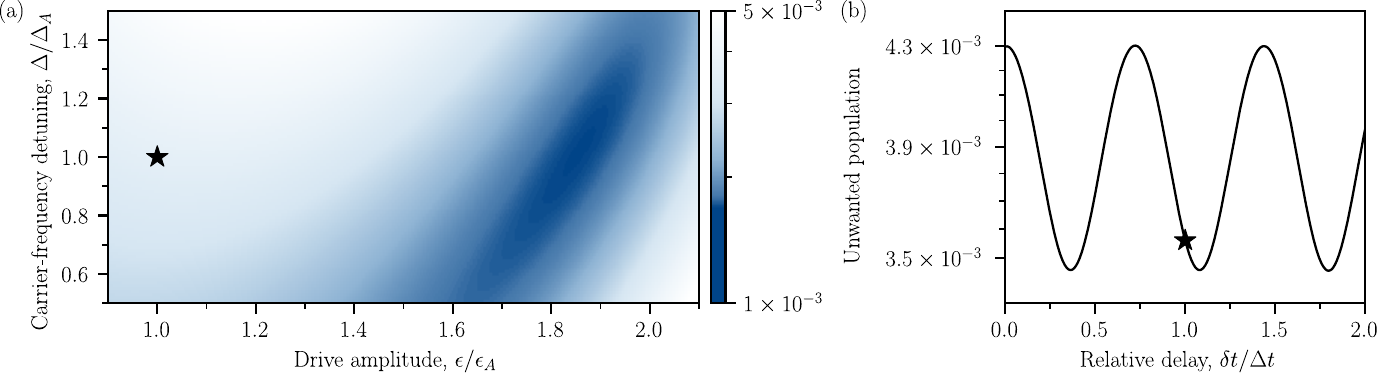}
\caption{\label{fig:ground_landscape} Endpoint unwanted population
\(P_{\rm unw}^{\rm gnd}\) dependence on control-sequence parameters
for evolution initialized in the ground state.
(a)~\(P_{\rm unw}^{\rm gnd}\) versus fluxonium \(A\) drive amplitude and carrier-frequency detuning, normalized to
the excitation-transfer-optimized values \(\epsilon_A\)
and \(\Delta_A\), respectively.
The other control-sequence parameters
\(\epsilon_B\), \(\Delta_B\), and \(\Delta t\)
are fixed at excitation-transfer-optimized values.
(b) \(P_{\rm unw}^{\rm gnd}\) versus the relative delay between the fluxonium \(A\) and \(B\) control pulses, normalized to the excitation-transfer-optimized value \(\Delta t\).
The other control-sequence parameters
\(\epsilon_A\), \(\Delta_A\), \(\epsilon_B\), and \(\Delta_B\)
are fixed at excitation-transfer-optimized values.
The stars indicate the excitation-transfer-optimized
\(t_g=49.33~\mathrm{ns}\) control sequence of Fig.~\ref{fig:transfer_dynamics}.}
\end{figure*}

The results above characterize excitation transfer along the pathway in
Eq.~\ref{eq:transfer_pathway}. Arbitrary-state transfer additionally
requires preservation of the ground branch and of the relative phase
between the two logical components.

\section{Microwave-driven arbitrary-state transfer}

For an arbitrary state, ideal state transfer between fluxonium \(A\)
and fluxonium \(B\) corresponds to
\begin{equation}
\alpha\lvert g0g\rangle
+
\beta\lvert f0g\rangle
\longleftrightarrow
\alpha\lvert g0g\rangle
+
\beta\lvert g0f\rangle ,
\label{eq:ideal_arbitrary_transfer}
\end{equation}
where \(\lvert\alpha\rvert^2+\lvert\beta\rvert^2=1\).
To fully characterize the simulated \(A\rightarrow B\) arbitrary-state
transfer 
we reconstruct the
process matrix by applying the excitation-transfer-optimized
control sequence to four input states under unitary evolution:
\(\lvert g0g\rangle\), \(\lvert f0g\rangle\),
\((\lvert g0g\rangle+\lvert f0g\rangle)/\sqrt{2}\), and
\((\lvert g0g\rangle+i\lvert f0g\rangle)/\sqrt{2}\).
For each input, the final density matrix is restricted to the
two-dimensional output subspace spanned by
\(\lvert g0g\rangle\) and \(\lvert g0f\rangle\), without
renormalization, so population outside this subspace is counted as
transfer error. The resulting process is represented in the Pauli
basis as
\begin{equation}
\mathcal{E}(\rho)
=
\sum_{m,n}
\chi_{mn}
\sigma_m \rho \sigma_n^\dagger .
\label{eq:process_matrix}
\end{equation}
where \(\sigma_m,\sigma_n\in\{I,X,Y,Z\}\) are the Pauli-basis
operators and \(\chi\) is the reconstructed process matrix. Ideal state transfer
corresponds to \(\chi_{II}=1\), with all other elements equal to zero,
and the process fidelity is therefore defined as
\(F_{\rm process}=\chi_{II}\).

For the \(t_g=49.33~\mathrm{ns}\) transfer control sequence of
Fig.~\ref{fig:transfer_dynamics}(b), the reconstructed process matrix
is presented in Fig.~\ref{fig:process_matrix}. The transfer accumulates a relative phase of
\(\theta=-165.6^\circ\), defined as the phase of the transferred
component relative to the ground branch, yielding
\(F_{\rm process}=1.564\%\) before phase correction, as shown in
Fig.~\ref{fig:process_matrix}(a). Applying the corresponding output phase correction
\(D=\mathrm{diag}(1,e^{-i\theta})\) in the ordered basis
\(\{\lvert g0g\rangle,\lvert g0f\rangle\}\) gives the process
matrix in Fig.~\ref{fig:process_matrix}(b), with
\(F_{\rm process}=99.810\%\). The low uncorrected process fidelity therefore primarily reflects the
accumulated relative phase rather than inefficient excitation transfer.
The stability of the relative-phase correction was tested under
representative control perturbations. A \(10\%\) variation of \(\epsilon_A\), \(\epsilon_B\),
\(\Delta_A\), and \(\Delta_B\) changes \(\theta\) by
\(-1.78^\circ\), \(-1.73^\circ\), \(0.96^\circ\), and
\(-1.46^\circ\), respectively, while a \(1\%\) variation of the
relative delay changes \(\theta\) by \(2.23^\circ\). Retaining the nominal phase correction \(D\), the largest phase
shift corresponds to a phase-induced error of only
\(3.8\times10^{-4}\).

\begin{figure}
\centering
\includegraphics[width=0.48\textwidth]{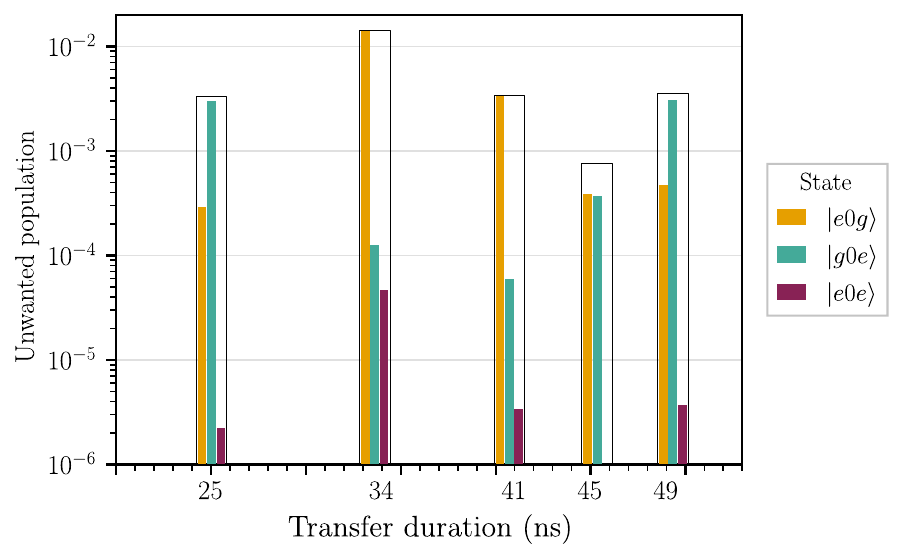}
\caption{\label{fig:ground_unwanted} Endpoint unwanted populations for evolution initialized in
\(\lvert g0g\rangle\) under the excitation-transfer-optimized control
sequences at different transfer durations. Colored bars show the
populations of selected unwanted dressed states, while open bars
indicate the total unwanted population \(P_{\rm unw}^{\rm gnd}\), which varies nonmonotonically with transfer
duration.}
\end{figure}

In order to identify the dominant source of the remaining process error, we
examine the evolution of the ground state \(\lvert g0g\rangle\) under
the same \(t_g=49.33~\mathrm{ns}\) control sequence.
The corresponding endpoint unwanted population is defined as
\begin{equation}
P_{\rm unw}^{\rm gnd}
=
1-F_{\rm gnd}(t_g)
=
1-\left|
\langle g0g|\hat U(t_g,0)|g0g\rangle
\right|^2.
\label{eq:ground_unwanted}
\end{equation}
The value \(P_{\rm unw}^{\rm gnd}=3.56\times10^{-3}\), indicated by the star in Fig.~\ref{fig:ground_landscape}, is more than an order
of magnitude larger than  \(P_{\rm unw}\)
for excitation transfer.
For unitary evolution, the process fidelity after exact
relative-phase correction can be expressed directly
in terms of the endpoint unwanted populations as
\begin{equation}
F_{\rm process}
=
\frac{1}{4}
\left(
\sqrt{1-P_{\rm unw}^{\rm gnd}}
+
\sqrt{1-P_{\rm unw}}
\right)^2.
\label{eq:process_fidelity}
\end{equation}
Therefore, the resulting process error
\(1-F_{\rm process}\simeq
(P_{\rm unw}^{\rm gnd}+P_{\rm unw})/2=1.90\times10^{-3}\)
is dominated by imperfect ground-branch preservation (the main contributions
are from the endpoint populations
of \(\lvert g0e\rangle\) and \(\lvert e0g\rangle\), see Fig.~\ref{fig:ground_unwanted}).
Modifying the control sequence, we reduce \(P_{\rm unw}^{\rm gnd}\) down to
\(1.69\times10^{-3}\) at \(1.856\times\epsilon_A\) and
\(1.02\times\Delta_A\) (Fig.~\ref{fig:ground_landscape}(a)),
increasing \(P_{\rm unw}\) by more than three orders of magnitude relative to its optimized value
(see Fig.~\ref{fig:transfer_landscape}(a)).
Consequently, for the modified control sequence, the resulting process error
\(1-F_{\rm process}\simeq4.94\times10^{-1}\)
is dominated by imperfect excitation transfer.
Comparison of Figs.~\ref{fig:transfer_landscape} and
\ref{fig:ground_landscape} reveals that the minima of
\(P_{\rm unw}\) and \(P_{\rm unw}^{\rm gnd}\) do not coincide
either in the amplitude--detuning plane or with respect
to the relative delay. Within the investigated range of
amplitudes and detunings, Eq.~\eqref{eq:process_fidelity} yields a minimum process error
of \(1.85\times10^{-3}\) at approximately \(\epsilon_A\) and
\(0.92\times\Delta_A\), slightly below the value of
\(1.90\times10^{-3}\) obtained for the excitation-transfer-optimized
control sequence. The nonmonotonic behavior of \(P_{\rm unw}^{\rm gnd}(t_g)\) (Fig.~\ref{fig:ground_unwanted}) and the mismatch of \(P_{\rm unw}\) and \(P_{\rm unw}^{\rm gnd}\) minima indicate that optimizing excitation transfer alone does not simultaneously optimize preservation of the ground branch.
High-fidelity arbitrary-state transfer therefore requires the two branches to be considered within the same optimization.

\section{Conclusion and outlook}

We have numerically studied microwave-driven quantum state transfer
between two fluxoniums coupled through a common half-wave resonator
and operated at fixed dc sweet-spot bias. Local flux drives activate
resonator-mediated excitation transfer without direct driving of
the bus or modulation of the qubit-bus couplings.
The reduced three-state model captures the dominant
transfer pathway and characteristic transfer time, while an accurate
evaluation of the endpoint error requires the full multilevel dynamics.
The optimized control sequence reaches an excitation-transfer fidelity
of 99.977\% for a 49.33~ns transfer
using rectangular drive pulses (abrupt turn-on
and turn-off).
Extending the analysis to arbitrary states gives a phase-corrected
process fidelity of 99.810\% for the same sequence.
The remaining process error closely follows the mean endpoint error
and is dominated by imperfect ground-branch preservation.
The minima of the endpoint unwanted populations
for excitation transfer and ground-branch preservation do not coincide
in control-parameter space, motivating joint optimization
of both logical branches in future studies.
Additional pulse shaping, including DRAG-type quadrature corrections
\cite{Rosenfeld2024}, may further suppress the unwanted transitions
involving \(\lvert e0g\rangle\) and \(\lvert g0e\rangle\).

Once the coherent ground-branch error is reduced, energy relaxation becomes an important limitation.
The benchmarks in Table~\ref{tab:relaxation} show that the shorter
control sequence is preferable under strong relaxation, whereas the
longer sequence reaches \(\mathcal F_{\rm exc}=99.9\%\) under
moderate relaxation.
For further suppression of relaxation-induced errors, the
integer-fluxonium regime provides a promising route.
At the zero-flux sweet spot, the \(g/f\) levels form the logical encoding and the direct one-photon \(g\leftrightarrow f\) transition is forbidden by the parity-selection rule \cite{AnIntegerFluxonium2026}. Experimentally,
\(T_{1,fe}\approx400\text{--}600~\mu s\) and
\(T_{1,eg}\approx200\text{--}300~\mu s \) were
measured, while the direct \(f\rightarrow g\) relaxation time was estimated to reach \(4\text{--}6~\mathrm{ms}\). These lifetimes are well above those used in our relaxation benchmarks. Moreover, using \(g/f\) as the computational encoding would directly match the transfer encoding of the present scheme and eliminate the additional \(e\leftrightarrow f\) encoding and decoding steps. An integer-fluxonium implementation would therefore provide a natural extension of the proposed architecture, although its modified spectrum and selection rules require reassessing the circuit parameters and transfer control sequence.

From an implementation perspective, the transfer tones near 267~MHz are compatible with filtered flux-control lines already demonstrated for fluxonium circuits \cite{SchirkProtected2026,Pan2026,Mazhorin2026}. The transfer carriers lie within the passband of strongly filtered Z lines, while higher-frequency noise remains attenuated, at the cost of distortion of the ideal rectangular pulse envelope. Since the protocol acts only through the local flux-control lines and does not directly drive the bus or modulate the qubit-bus couplings, no additional on-chip bus-drive line or tunable coupling element is required.

\section*{Acknowledgements}

The authors acknowledge A. V. Ustinov for supporting this work and A. A. Kugut for developing numerical tools that facilitated computationally demanding simulations. This work was supported by the Federal Academic Leadership Program Priority 2030 (NUST MISIS Strategic Technology Project "Quantum Internet"). 
The simulations of unitary and dissipative evolution were supported by
the Russian Science Foundation under Grant No.~26-12-00445.

\end{document}